\documentclass[11pt,letterpaper]{article}
\usepackage[letterpaper,margin=1in]{geometry}
\usepackage{amsmath,amssymb,amsthm,microtype}
\usepackage[hidelinks]{hyperref}
\usepackage{xcolor}
\usepackage{enumitem}
\usepackage{xspace}
\setlist[enumerate]{leftmargin=*,topsep=3pt,itemsep=2pt}
\usepackage{authblk}

\makeatletter
\renewcommand\paragraph{\@startsection{paragraph}{4}{\z@}%
  {2ex \@plus .5ex \@minus .2ex}%   space before (default 3.25ex plus 1ex minus .2ex)
  {-0.6em}%                         negative = run-in title; this is the gap after it
  {\normalfont\normalsize\bfseries}}
\makeatother

\newcommand{\eat}[1]{}

\newtheorem{theorem}{Theorem}
\newtheorem{lemma}[theorem]{Lemma}

\newtheorem{corollary}[theorem]{Corollary}
\newcommand{\E}{\mathbb E}
\newcommand{\OPT}{\operatorname{OPT}}
\newcommand{\cost}{\operatorname{cost}}
\newcommand{\SOAR}{\textnormal{\textsc{Soar}}\xspace}
\newcommand{\FB}{\textnormal{\textsc{Fair-Bias}}\xspace}

\title{A Constant-Competitive Algorithm for Stochastic Online Metric Matching}

\author[1,2]{Nikhil Bansal}
\author[1]{Sreenivas Gollapudi}
\author[1,3]{Peyman Jabbarzade}
\author[1,4]{Debmalya Panigrahi}
\author[1]{Manish Purohit}
\author[1]{Mohammad Roghani}

\affil[1]{Google Research}
\affil[2]{University of Michigan}
\affil[3]{University of Maryland, College Park}
\affil[4]{Duke University}

\date{}
\begin{document}

\maketitle

\begin{abstract}
We give an $11$-competitive algorithm for the stochastic online metric 
matching problem. This improves the best-known prior bound of 
$O((\log \log \log n)^2)$ due to Gupta, Guruganesh, Peng, and Wajc
for this problem. 
\end {abstract}

\section{Introduction}\label{sec:introduction}In the online metric matching problem, there are $n$ servers in a metric space
that are known offline and $n$ requests in the same metric space that arrive online.
On arrival, a request has to be matched to a previously unmatched server, at cost equal 
to their distance. The goal is to minimize the total cost of the matching. 
In the adversarial model, this problem admits a
deterministic $(2n-1)$-competitive algorithm, and this bound is tight
for deterministic algorithms~\cite{KP,KMV}. 
Using randomization, 
Bansal, Buchbinder, Gupta, and Naor improved the competitive ratio to 
$O(\log^2 n)$~\cite{BBGN}, bringing it to within a quadratic factor of the 
best-known lower bound of $\Omega(\log n)$~\cite{MNP,Raghvendra}. 
Resolving this gap remains a major open question in online algorithms.

In this paper, we consider the {\em stochastic} version of the online 
metric matching problem.
In this variant, introduced by Gupta, Guruganesh, Peng, and Wajc~\cite{GGPW}, 
the online requests, instead of being adversarial, are 
drawn i.i.d. from a known distribution. They proposed an algorithm
for this problem called \FB,
and showed that it is $O((\log \log \log n)^2)$-competitive
in general metrics and $9$-competitive in tree metrics. Note that 
this is a substantial improvement over the adversarial case, where
there is a lower bound of $\Omega(\log n)$, even for a uniform metric.
Gupta {\em et al.} posed 
the problem of obtaining an $O(1)$-competitive algorithm in general 
metrics as an open question, and commented that their \FB algorithm
might even have a better analysis establishing a constant bound. 

An alternative algorithm for the same problem, called \SOAR, was
proposed in later work by Chen, Kanoria, Kumar, and Zhang~\cite{CKKZ}.
Intuitively, the idea is to act as the offline optimum would if the rest of the input looked like a fresh sample. More formally,
\SOAR works as follows.
Suppose a new request arrives when there are $j$ free servers left.
Draw $j-1$ imaginary requests from the same input distribution and match these and
the real request optimally to the free servers. Commit only the real request's
edge, and discard all the other $j-1$ edges from the matching. This process
continues until all servers are matched.

\subsection{Our Result}

Our main result is to show that the \SOAR algorithm is $11$-competitive
for the stochastic online metric matching problem,
thereby settling the open question of Gupta {\em et al.} 
To describe the result, let us start by formalizing the problem.
Let $S=(s_1,\ldots,s_n)$ be any fixed list of servers in a finite
metric space $(\mathcal X,d)$ that is known offline to the algorithm. 
The online requests $R=(R_1,\ldots,R_n)$ are drawn 
i.i.d. from a known distribution $\mu$ defined on the metric space. 
The algorithm must match each request to an available server immediately and
irrevocably on arrival. We denote the optimal benchmark
$\OPT_\mu(S):=\E [M(S,R)]$, where $M(S, R)$ is the minimum cost of a matching
between $S$ and $R$, and expectation is taken over the randomness of $R$.

\begin{theorem}\label{thm:main}
For every metric space $(\mathcal X, d)$, server locations $S$, and 
request distribution $\mu$, the \SOAR algorithm has an expected cost 
at most $11\,\OPT_\mu(S)$. 
\end{theorem}

\paragraph{Competitive Ratio of the \FB algorithm.}
We also show an interesting connection between the \SOAR and \FB algorithms.
Technically, the \FB algorithm, as defined in \cite{GGPW}, is for the special
case where all requests are drawn from the uniform distribution over 
server locations $S$ (call this distribution $\nu$). 
We show that when the requests are drawn from $\nu$, 
the competitive ratio of \FB is bounded by that of \SOAR. 

\begin{lemma}\label{lem:fb-vs-soar}
For every finite metric space $(\mathcal X, d)$ and server list 
$S = (s_1,\ldots,s_n)$, under i.i.d.\ request arrivals from $\nu$, we have
\[
\E[\cost(\FB)] \le \E[\cost(\SOAR)] \le 11\,\OPT_\nu(S).
\]
\end{lemma}

This lemma has two consequences. The first is due
to a reduction of \cite{GGPW}, who showed that any $\alpha$-competitive 
algorithm for the input distribution $\nu$ can be extended to a
$(2\alpha+1)$-competitive algorithm for an arbitrary input distribution $\mu$.
Using \FB to denote this extended version as well, this implies
a competitive ratio of $23$ for the \FB algorithm.

\begin{theorem}\label{thm:fb}
For every finite metric space $(\mathcal X, d)$, server locations $S$, and 
request distribution $\mu$, the \FB algorithm has an expected cost 
at most $23\,\OPT_\mu(S)$. 
\end{theorem}

\paragraph{Extension to Unknown Distributions.}
The second implication is for the {\em unknown} i.i.d.\ model, i.e., 
when the request distribution $\mu$ is unknown to the algorithm.
Gupta {\em et al.}~\cite{GGPW} asked whether the competitive ratio in 
this model is closer to that of the known i.i.d.\ model or to the random-order 
model, where $\Theta(\log n)$ is known to be the tight competitive bound~\cite{Raghvendra}. 
Recent works by 
Harada~\cite{Harada} and by Fakcharoenphol, Manurangsi, and 
Vajanopath~\cite{FMV} have answered this question by showing that if \FB 
is $\rho$-competitive under i.i.d.\ arrivals from the uniform distribution $\nu$, 
then there exist algorithms that are respectively
$(6\rho+1)$- and $(4\rho+1)$-competitive for an unknown input distribution $\mu$.
In particular, we apply Lemma~\ref{lem:fb-vs-soar} to the {\sc Empirical-Fair-Bias}
algorithm of \cite{FMV} to get the following result for the unknown i.i.d.\ setting.

\begin{theorem}\label{thm:unknown}
For every finite metric space $(\mathcal X, d)$, server locations $S$, and 
an unknown request distribution $\mu$, the {\sc Empirical-Fair-Bias} algorithm
of Fakcharoenphol, Manurangsi, and Vajanopath \cite{FMV}
has an expected cost at most $45\,\OPT_\mu(S)$. 
\end{theorem}

The proof of Lemma~\ref{lem:fb-vs-soar}, as well as its consequences described above, is
given in Appendix~\ref{sec:fairbias}.

%\nikhil{Seems too dense. Perhaps reduce to couple of lies and move the rest to Appendix A?}

%In Appendix~\ref{app:unknown}, we show via Lemma~\ref{lem:identity} that at every 
%step, the randomized matching rule induced by \SOAR is a feasible solution to 
%the linear program solved by \FB, which implies that the expected cost of \FB on 
%$\nu$ is at most that of \SOAR on $\nu$, and hence $\rho \le 11$ by 
%Theorem~\ref{thm:main}. Combining this bound with Theorem~1.2 of~\cite{FMV} and 
%Theorem~6.2 of~\cite{Harada} immediately yields $45$-competitive and 
%$67$-competitive online algorithms, respectively, for unknown i.i.d.\ 
%distributions.

%\nikhil{Do we want to highlight FAIR-BIAS <= SOAR as a separate result. Since it holds the explicit open question we mention earlier?}

\paragraph{Lower Bound.}
Finally, we give a simple lower bound which shows that even when the request distribution $\mu$ is known and the metric is uniform, no online algorithm can achieve a competitive ratio better than $e/2 - o(1) \approx 1.36$. 
\begin{theorem}\label{thm:lb}
For $n$ servers, no online algorithm for stochastic online metric matching achieves a competitive ratio better than $e/2 - O(1/n)$, even on a uniform metric.
\end{theorem}
For completeness, we include a short argument in Appendix~\ref{app:lb} that establishes this lower bound.

\subsection{Our Techniques}
Our analysis starts by recalling two known facts \cite{CKKZ,SYY,YY}. 
The first is a reduction: if \SOAR is $c$-competitive for the 
special case where $S$ is also drawn independently 
from the same distribution $\mu$, then it is $(2c+1)$-competitive 
for the general problem with arbitrary $S$. 
Second, in the special case of $S$ being drawn independently from $\mu$, 
the expected cost of the matched edge in \SOAR
when $j$ servers are left is given by $a_j/j$, where 
$a_j$ is the expected optimal cost for an instance with $|S| = |R| = j$.
Combining these two facts, the goal reduces to bounding 
$T_n := \sum_{j=1}^n a_j/j$ against the optimal cost $a_n$. We show a bound
$T_n \le 5 a_n$, which then establishes Theorem~\ref{thm:main}
via the above reduction.

Our first observation is that $a_j$ is non-decreasing in $j$.
Note that this is not immediate since adding more pairs can 
decrease the minimum matching cost in general. However, when
these pairs are drawn from the same distribution, we show via
a duality argument that the expected minimum matching cost
cannot decrease. Monotonicity of $a_j$, on its own, only gives
a bound of $H_n = \sum_{i=1}^n \frac1i = O(\log n)$ on the competitive
ratio. To improve this to $O(1)$, we must also show that $a_j$
grows at a sufficiently steep rate. Our main technical claim 
is that for all $1 \le j \le k$,
\begin{equation}\label{eq:growth}
a_k \ge \tfrac{1}{2}(H_k - H_j + 1)\,a_j, \text{ where } H_j = \sum_{i=1}^j \frac{1}{i}.
\end{equation}
To interpret this bound, imagine setting $k=e^3 j$, which gives $H_k - H_j \approx 3$
by substituting the discrete harmonic sums $H_k$ and $H_j$ by their corresponding 
integrals that evaluate to $\ln k$ and $\ln j$, respectively. Therefore, \eqref{eq:growth}
gives $a_{e^3 j} \gtrsim 2 a_j$ for all $j$. Grouping the sum $\sum_{j=1}^n a_j/j$
into geometric intervals $j \in [1, e^3], [e^3, e^6], \ldots$ and using monotonicity, 
we get $\sum_{j=1}^n a_j/j \le e^3 \left(a_{e^3} + a_{e^6} + \ldots\right) \lesssim e^3 (4 a_n)$,
where the last (approximate) inequality uses the fact that the series within parentheses 
is an (approximately) doubling geometric series. A more careful calculation
improves the bound from $4 e^3 a_n$ to $5 a_n$ and makes the inequalities precise.

This leaves us with our main task, that of establishing \eqref{eq:growth}.
We start with a size-$k$ instance and create a random number 
of copies of each pair in a way that two properties hold. The first is an upper bound
on the expected cost of matching all the copies against that of the instance without 
copies (i.e., $a_k$) as a function of the expected number of copies at each location. 
At the same time, 
retaining only the $j$ most-copied pairs gives a general size-$j$ problem instance, 
but where each pair has a large number of copies. This helps 
lower bound the expected cost of matching all the copies against $a_j$. Combining 
these two bounds, we derive \eqref{eq:growth}.

\subsection{Prior Work}
% \debmalya{
% Gupta, Guruganesh, Peng, and Wajc~\cite{GGPW}
% introduced $\FB$ for i.i.d.\ requests. They proved a ratio of
% $O((\log\log\log n)^2)$ on general metrics and $9$ on trees.
%  For unknown laws
% without advance samples, Harada~\cite{Harada} and Fakcharoenphol et al.\
% \cite{FMV} give reductions to the uniform-arrival guarantee for $\FB$.
% Theorem~\ref{thm:main} gives an explicit bound for the sampling policy $\SOAR$.

% In Euclidean spaces, Kanoria~\cite{Kanoria} studied the effect of dimension
% on the cost of stochastic spatial matching, and Chen et al.~\cite{CKKZ}
% introduced $\SOAR$ in their work on feature-based matching.
% Saberi, Yang, and Yu~\cite{SYY}, and Yang and Yu~\cite{YY}, relate arbitrary
% server locations to the model in which both sides are sampled from the request
% law. They also express the cost of $\SOAR$ in terms of offline matchings at
% smaller sample sizes. Li, Vitercik, and Yang~\cite{LVY} study a different
% sample model, with one advance sample from each of several smooth request
% distributions. Here the request law is common to all arrivals, and our bounds
% are uniform in the metric and the law.
% }

\paragraph{Stochastic online metric matching.}
Gupta, Guruganesh, Peng, and Wajc~\cite{GGPW} initiated the study of minimum-cost 
online metric matching under known i.i.d.\ arrivals, introducing \FB and proving 
competitive ratios of $O((\log\log\log n)^2)$ on general metrics and $9$ on tree 
metrics. As discussed above, Harada~\cite{Harada} and Fakcharoenphol, Manurangsi, 
and Vajanopath~\cite{FMV} recently extended these guarantees via black-box 
reductions to unknown i.i.d.\ distributions without advance samples. A parallel 
line of research has studied stochastic spatial matching in Euclidean spaces. Kanoria~\cite{Kanoria} studied the effect of dimension
on the cost of stochastic spatial matching. Chen, 
Kanoria, Kumar, and Zhang~\cite{CKKZ} introduced the sampling policy \SOAR in 
their study of feature-based dynamic matching. 
Building on \SOAR, Saberi, Yang, and Yu~\cite{SYY} and Yang and Yu~\cite{YY} reduced arbitrary fixed server locations to the model where servers are also sampled from the request distribution, expressed the expected cost of \SOAR in terms of smaller offline matchings, and established $O(1)$-competitiveness on Euclidean spaces for smooth 
distributions. 
Li, Vitercik, and Yang~\cite{LVY} studied a related smoothed model on Euclidean spaces in which requests arrive from distinct smooth distributions with one advance 
sample per distribution.
Here the request law is common to all arrivals, and our bounds
are uniform in the metric and the law.

\paragraph{Adversarial and random-order metric matching.}
In the classical adversarial model, Kalyanasundaram and Pruhs~\cite{KP} and 
Khuller, Mitchell, and Vazirani~\cite{KMV} independently introduced online 
minimum-cost metric matching and gave optimal $(2n-1)$-competitive deterministic 
algorithms. Using randomized tree embeddings, Meyerson, Nanavati, and 
Poplawski~\cite{MNP} obtained the first polylogarithmic randomized bound of 
$O(\log^3 n)$, which Bansal, Buchbinder, Gupta, and Naor~\cite{BBGN} improved to 
$O(\log^2 n)$, whereas $\Omega(\log n)$ remains the best known lower bound on 
general metrics~\cite{MNP}. Even on the real line, the problem has proved 
surprisingly delicate. Fuchs, Hochst\"attler, and Kern~\cite{FHK} ruled out 
$9$-competitive deterministic algorithms on the line, Gupta and Lewi~\cite{GL} 
obtained $O(\log n)$-competitive randomized algorithms for the line and doubling 
metrics, and following sublinear and polylogarithmic deterministic bounds by 
Antoniadis {\em et al.}~\cite{ABN} and Nayyar and Raghvendra~\cite{NR}, 
Raghvendra~\cite{Rag18} proved that the deterministic $t$-net algorithm achieves 
$O(\log n)$ on the line. On the lower-bound side, Peserico and 
Scquizzato~\cite{PS} recently established an $\Omega(\sqrt{\log n})$ barrier for 
randomized algorithms on the line, ruling out $O(1)$-competitiveness even in one 
dimension under adversarial arrivals. Beyond worst-case orderings, 
Raghvendra~\cite{Raghvendra} showed that the deterministic $t$-net algorithm 
achieves a tight $\Theta(\log n)$ competitive ratio in the random-order model on 
general metrics (see also~\cite{NR} for refined instance-dependent guarantees). 
Related variants allow server capacities as in the online transportation 
problem~\cite{KP00} or bounded recourse via reassignments~\cite{GKS}.

\paragraph{Online bipartite matching.}
More broadly, online matching has been a cornerstone of online algorithms since 
the seminal work of Karp, Vazirani, and Vazirani~\cite{KVV}, who studied 
maximum-cardinality unweighted online bipartite matching under adversarial 
one-sided arrivals and proved that the randomized {\sc Ranking} algorithm 
achieves the optimal $1 - 1/e$ competitive ratio. This tight $1 - 1/e$ guarantee 
was subsequently extended to vertex-weighted bipartite matching by Aggarwal 
{\em et al.}~\cite{AGKM} and to budgeted allocations in the AdWords problem by 
Mehta, Saberi, Vazirani, and Vazirani~\cite{MSVV} and Buchbinder, Jain, and 
Naor~\cite{BJN}. Mirroring the progression in metric matching, relaxations of 
adversarial arrivals have been central to bypassing worst-case barriers in 
maximization settings (see the survey of Huang, Tang, and Wajc~\cite{HTW}). Under 
random-order arrivals, Goel and Mehta~\cite{GM} showed that the greedy algorithm 
attains $1 - 1/e$ for AdWords, Karande, Mehta, and Tripathi~\cite{KMT} and 
Mahdian and Yan~\cite{MY} proved that {\sc Ranking} beats $1 - 1/e$ for 
unweighted bipartite matching (extending automatically to unknown i.i.d.\ 
arrivals), and Kesselheim {\em et al.}~\cite{KRTV} obtained an optimal $1/e$-competitive 
algorithm for general edge-weighted bipartite matching. Under known i.i.d.\ 
arrivals, Feldman, Mehta, Mirrokni, and Muthukrishnan~\cite{FMMM} first broke the 
$1 - 1/e$ barrier via offline flow decompositions, initiating a rich literature on 
online stochastic matching.

\paragraph{Concurrent and Independent Work.}
In concurrent and independent work, Fakcharoenphol, Manurangsi, and Vajanopath~\cite{FMV} and Fan and Kang~\cite{FK} both establish that the \FB algorithm of Gupta {\em et al.}~\cite{GGPW} is also $O(1)$-competitive. Their competitive ratios are at least $10000$ and $700$, respectively.

\section{Reduction from fixed to i.i.d.\ servers}\label{sec:reduction}This reduction already appears in \cite{CKKZ,SYY,YY}, but we give it 
here for completeness.

Let $S_j$ be a uniformly chosen subset of $S$ of size $j$
and let $R_j$ denote $j$ independent requests drawn from $\mu$. 
We denote
$b_j(S):=\E[M(S_j,R_j)]$, which means $b_n(S)=\OPT_\mu(S)$.
We also denote
$a_j=\E[M(X_j,Y_j)]$, where $X_j, Y_j$ are independent multisets of 
size $j$, each formed by $j$ independent draws from $\mu$. To distinguish the two cases,
we call the first {\em fixed servers} and the second 
{\em i.i.d. servers}. 

First, we rewrite the expected cost of the \SOAR algorithm 
in the two cases in terms of $b_j(S)$ and $a_j$, respectively.

\begin{lemma}[Cost of resampling {\cite{CKKZ,SYY,YY}}]\label{lem:identity}
With fixed servers, $\E[\cost(\SOAR)]=\sum_{j=1}^n b_j(S)/j$.
With i.i.d.\ servers, the expectation is
$T_n:=\sum_{j=1}^n a_j/j$.
\end{lemma}
\begin{proof}
Consider the situation where $j$ servers are left unmatched.
Fix the unmatched server indices and locations just before a request
arrives. Now, randomly permute the real request and the $j-1$ fake requests
generated by \SOAR. Given this shuffled
list, the real request occupies a uniform position. The real edge is therefore
a uniform edge of the optimal matching, and its server is uniform among the
$j$ indices of unmatched servers. By induction, the unmatched indices 
at this stage form a uniform
$j$-subset of the original indices. The current list of $j$ requests is independent
of those servers, so the expected cost paid by the matched edge is $b_j(S)/j$. 
In the second case, since $S\sim\mu^n$,
taking expectation over $S$ gives $\E[b_j(S)]=a_j$.
\end{proof}

\begin{lemma}[Fixed vs i.i.d.\ servers]\label{lem:fixed}
For every $S$ and $1\le j\le n$,
\[
           \frac{b_j(S)}{j}\le \frac 1n\OPT_\mu(S)+\frac{a_j}{j},
\]
and $a_n\le 2\OPT_\mu(S)$.
Consequently, $T_n\le c\,a_n$ implies $\SOAR$ is $(2c+1)$-competitive
for fixed servers.
\end{lemma}
\begin{proof}
Draw an independent list $P\sim\mu^n$ and fix an optimal matching
from $S$ to $P$. Select $j$ server indices uniformly and let $P_j$ be their
partners in $P$. By symmetry, $P_j$ is a uniform $j$-subset of $P$. Therefore,
$P_j$ represents $j$ independent draws from $\mu$, and they are independent
of the requests $R_j$ generated by \SOAR. (Recall that $R_j$ consists of a 
real request and $j-1$ fake requests.) Now, create a matching 
between the unmatched servers in $S$ and $R_j$ by first using
the matching to $P_j$ and then, an optimal matching between $P_j$
and $R_j$. The first matching has expected cost
$(j/n)\OPT_\mu(S)$ and the second has expected cost $a_j$.
Using triangle inequality and dividing throughout by $j$, we get 
\[
           \frac{b_j(S)}{j}\le \frac 1n\OPT_\mu(S)+\frac{a_j}{j}.
\]

Next, create a matching between $P$ and $R_n$ by using an optimal 
matching between $P$ and $S$, and one between $S$ and $R_n$. 
Again, using triangle inequality and taking expectations, we get
$a_n\le 2\OPT_\mu(S)$.

Finally, summing the first inequality and using Lemma~\ref{lem:identity} gives
\[
    \E[\cost(\SOAR)] = \sum_{j=1}^n \frac{b_j(S)}{j}
    \le\OPT_\mu(S)+\sum_{j=1}^n \frac{a_j}{j}
    = \OPT_\mu(S)+T_n.
\]
This implies that if \SOAR is $c$-competitive for i.i.d.\ servers,
then it is $(2c+1)$-competitive for arbitrary fixed servers.
\end{proof}

\section{The growth bound}\label{sec:growth}In this section, we prove the growth bound~\eqref{eq:growth} and use it to
show that $T_n\le 5a_n$ when the servers are also drawn independently from
$\mu$. The reduction in Lemma~\ref{lem:fixed} then gives
Theorem~\ref{thm:main} for arbitrary server locations $S$.

\subsection{The average-cost lemma}\label{sec:copy}
We start by creating a tool that we call the average-cost lemma, which
tracks the increase of average expected matching cost when the two 
sides of the matching grow in different ways: the left side creates 
additional copies of an initial set of locations while the right 
side draws fresh samples from the distribution $\mu$. This average-cost
lemma will be useful in the next step where we track the growth 
of expected matching cost where both sides grow using the same process,
that of creating additional copies of an existing set of location-pairs.

Let $S_k$ be a list of $k\ge 1$ servers, which may be random, and let $R_k$
be a list of $k$ independent requests drawn from $\mu$, independently of
$S_k$. Starting with these locations $S_k, R_k$, we grow them to a larger
list by iteratively using the following process. For any $\ell \ge k$,
given lists $S_\ell$ and $R_\ell$ of size $\ell$, form $S_{\ell+1}$
by selecting one of the $\ell$ server entries uniformly at random and
appending a copy of it. Each copy is eligible for selection in subsequent
steps. (Note that, in effect, each location in $S_\ell$ is being selected
proportional to its existing multiplicity of servers.)
Form $R_{\ell+1}$ by appending a fresh independent request drawn
from $\mu$. The choices of server entries are independent of the requests.
Write $L_\ell=\E[M(S_\ell,R_\ell)]$ for the expected optimal matching cost
between $S_\ell$ and $R_\ell$.

\begin{lemma}[Average-cost lemma]\label{lem:average}
In the process described above, the expected average cost per edge in an 
optimal matching is non-increasing. In other words, for every $\ell\ge k$,
\[
    \frac{L_{\ell+1}}{\ell+1}\le \frac{L_\ell}{\ell}.
\]
\end{lemma}
\begin{proof}
Fix the current server list $S_\ell$ and all $\ell+1$ requests
$R_{\ell+1}=(r_1,\ldots,r_{\ell+1})$. Let $F_i = M(S_\ell, R_{\ell+1} \setminus \{r_i\})$ denote the optimal cost
of matching $S_\ell$ to these requests after omitting $r_i$.
To construct a matching between $S_{\ell+1}$ and $R_{\ell+1}$, first
match $S_\ell$ optimally to $R_\ell$ at cost $F_{\ell+1}$. Let $s$ be
the server entry chosen for duplication and let $r_i$ be its partner
in this matching. Assign $r_i$ to the new copy of $s$ and rematch the
original $S_\ell$ optimally to the other $\ell$ requests. The resulting
matching costs $d(s,r_i)+F_i$.

As $s$ ranges over the $\ell$ server entries, its partner ranges over
the first $\ell$ request entries exactly once. Thus the edge costs
$d(s,r_i)$ sum to $F_{\ell+1}$, and the rematching costs sum to
$\sum_{i=1}^\ell F_i$. Since $s$ is chosen uniformly from $S_\ell$, 
the optimal cost satisfies
\[
    \E\bigl[M(S_{\ell+1},R_{\ell+1})\mid S_\ell,R_{\ell+1}\bigr] 
    \le \frac{1}{\ell}\left(F_{\ell+1}+\sum_{i=1}^\ell F_i\right)
    =\frac{1}{\ell}\sum_{i=1}^{\ell+1}F_i.
\]
Omitting any $r_i$ leaves $\ell$ i.i.d.\ samples from $\mu$ independent
of $S_\ell$. So, $\E[F_i]=L_\ell$ for every $i$. Therefore, 
$L_{\ell+1}\le (\ell+1)L_\ell/\ell$. Dividing by $\ell+1$
proves the lemma.
\end{proof}

We now use the above lemma to establish a growth bound when 
location-pairs are duplicated. 
Take $k$ server--request pairs $(s_i,r_i)$ with all $2k$ locations drawn
independently from $\mu$. (Recall that the expected optimal matching cost 
of this size-$k$ instance is denoted $a_k$.) 
Independently of the locations, give each pair a
multiplicity $G_i$, where the $G_i$ are i.i.d.\ positive geometric random
variables of mean $g$. (This means that independently for each $i$,
we toss a coin with bias $p=1/g$ for heads until we see the first heads.
$G_i$ is the total number of coin tosses, i.e., all 
the tails and the first heads.)
Make $G_i$ copies of $s_i$ in the server list and
$G_i$ copies of $r_i$ in the request list. We call this a $g$-expanded
instance of size-$k$. 

\begin{corollary}[Geometric multiplicities]\label{cor:geometric}
 The expected optimal matching cost of the $g$-expanded instance of 
 size-$k$ is at most $2g\,a_k$.
\end{corollary}
\begin{proof}
Let $\ell=\sum_i G_i$. Note that conditioned on the value of $\ell$, 
all vectors $G_1, G_2, \ldots, G_k$ with $G_i \ge 1$ and 
$\sum_{i=1}^k G_i = \ell$ are equally likely. To see this, 
note that each such vector is generated by $\ell-k$ tails and $k$ heads
(in specific positions) in $\ell$ independent tosses of a $p$-biased coin. 
This is also exactly identical to the copying process in
Lemma~\ref{lem:average}. To see this, suppose
all multiplicity vectors at size $\ell$ are equally likely. A vector
$(c_1,\ldots,c_k)$ at size $\ell+1$ has probability proportional to
$\sum_{i: c_i > 1} (c_i-1)/\ell=(\ell+1-k)/\ell$, which is independent of 
the actual vector.
(The base case of the induction is at $(1,\ldots,1)$, which is guaranteed
by the fact that each $G_i \ge 1$).

Fix $\ell$, and draw a list of $\ell$ fresh samples from $\mu$,
independently of both expanded lists of servers and requests. 
By Lemma~\ref{lem:average}, matching the
expanded server list to this common list has conditional expectation 
at most $(\ell/k)\ a_k$, since $L_k=a_k$. The same bound holds for matching
the expanded request list to the common list. Composing the two matchings
through the common list by using the triangle inequality, and taking 
expectation over $\ell$ gives the corollary.
\end{proof}

\subsection{The growth bound}
Corollary~\ref{cor:geometric} bounds the expected cost of a $g$-expanded
instance from above in terms of $a_k$. To relate this cost to $a_j$,
consider the $j$ most-copied pairs in the same instance. Their
multiplicities are large, and because they are selected by multiplicity
alone, their locations are identically distributed to those of a size-$j$ 
instance. To turn
their large multiplicities into a lower bound, we use a dual solution for
the retained pairs to lower bound the cost of the full instance.

Start with a size-$j$ instance $(S_j,R_j)$. Give both endpoints of
pair $i$ the same positive multiplicity $W_i$, with $\E[W_i]=h$.
Let $C_0$ be the optimal matching cost after making these copies.
Now choose any multiplicities for additional pairs, then draw their
endpoints independently from $\mu$. Let $C$ be the optimal matching
cost after adding these pairs.

To compare $C$, $C_0$, and $M(S_j,R_j)$, we use the dual of the
min-cost flow formulation of matching. Consider a fixed instance
$(S,R)$ and a finite set $D$ containing all its locations. At each
location $u\in D$, let $b_u$ be the number of servers minus the number
of requests. We send flow from locations with excess servers to
locations with excess requests. The primal and dual LPs are
\[
\begin{array}{@{}c@{\qquad}c@{}}
\textbf{Primal} & \textbf{Dual} \\[0.5em]
\begin{aligned}[t]
  \min\quad & \sum_{u,v\in D} d(u,v)x_{uv} \\
  \text{s.t.}\quad
    & \sum_{v\in D}(x_{uv}-x_{vu})=b_u && (u\in D) \\
    & x_{uv}\ge 0 && (u,v\in D)
\end{aligned}
&
\begin{aligned}[t]
  \max\quad & \sum_{u\in D} b_u p_u \\
  \text{s.t.}\quad
    & p_u-p_v\le d(u,v) && (u,v\in D) \\
    & p_u\in\mathbb R && (u\in D).
\end{aligned}
\end{array}
\]
A matching gives a feasible flow of the same cost. Conversely, an
integral optimal flow can be decomposed into paths from surplus to
deficit locations and cycles. Discard the cycles and shortcut each
path to a single edge. By the triangle inequality, the cost does
not increase. The remaining servers and requests can be matched
at their own locations for free. Thus the primal optimum is $M(S,R)$.

We call the dual variables $p_u$ \emph{prices}. By strong duality,
optimal prices satisfy
\[
    M(S,R)=\sum_{u\in D}b_up_u
           =\sum_{s\in S}p_s-\sum_{r\in R}p_r,
\]
where each entry contributes the price at its location. In particular,
a server and a request at the same location have opposite
contributions to the objective.

\begin{lemma}[Monotonicity with multiplicities]\label{lem:weighted}
We have $\E[C]\ge \E[C_0]\ge hM(S_j,R_j)$.
\end{lemma}

\begin{proof}
To use the same prices after adding pairs, we first extend them
to any new location. Take optimal prices for a fixed instance on $D$
and shift them so that $\min_{u\in D}p_u=0$. This preserves both the
dual constraints and the objective, since $\sum_{u\in D}b_u=0$.
For any location $x$, set
\[
    \widehat p(x)=\max\left\{0,\max_{u\in D}
                                  \bigl(p_u-d(u,x)\bigr)\right\}.
\]
For $v\in D$, dual feasibility gives $p_u-d(u,v)\le p_v$ for every
$u\in D$, with equality at $u=v$. Hence $\widehat p(v)=p_v$.
To check feasibility at any locations $x,y$, the triangle inequality
gives
\[
    p_u-d(u,x)
    \le p_u-d(u,y)+d(x,y)
    \le \widehat p(y)+d(x,y)
    \qquad (u\in D).
\]
The zero term in the maximum satisfies the same bound, so
$\widehat p(x)-\widehat p(y)\le d(x,y)$. Thus the extended prices
remain dual feasible when new locations are added. They are bounded
between $0$ and $\max_{u\in D}p_u$.

For the first inequality in the lemma, fix all multiplicities and use optimal
prices for the copied instance of cost $C_0$. The copied pairs
contribute $C_0$ to the dual objective. Each additional pair has
expected contribution zero, since its server and request have the
same distribution and their prices enter the objective with opposite signs.
The inequality follows from weak duality.

For the second inequality, use optimal prices for $(S_j,R_j)$
before making any copies. After copying, pair $i$ contributes
$W_i(p_{s_i}-p_{r_i})$ to the dual objective. Since every $W_i$ has mean $h$, the expected
dual objective is
\[
    h\sum_{i=1}^j(p_{s_i}-p_{r_i})=h\ M(S_j,R_j).
\]
Again, weak duality gives $\E[C_0]\ge h\ M(S_j,R_j)$.
\end{proof}

As a first application, consider growing a size-$j$ instance by a single
independent server--request pair, each drawn independently from $\mu$. 
We show that the expected optimal matching cannot decrease in cost as a
result of this growth.
\begin{corollary}[Monotonicity]\label{cor:monotonicity}
For every $j\ge 1$, $a_{j+1}\ge a_j$.
\end{corollary}
\begin{proof}
Draw the $2j$ locations in $(S_j,R_j)$ independently from $\mu$ and
append one fresh server--request pair, with both endpoints drawn
independently from $\mu$. Give every pair unit multiplicity.
Conditional on $(S_j,R_j)$, Lemma~\ref{lem:weighted} with $h=1$ gives
\[
    \E[C\mid S_j,R_j]\ge M(S_j,R_j).
\]
Taking expectation over $(S_j,R_j)$ gives $a_{j+1}\ge a_j$.
\end{proof}

We now sharpen monotonicity by proving the lower bound~\eqref{eq:growth}
on the rate at which $a_j$ grows.

\begin{lemma}[Growth bound]\label{lem:growth}
For all integers $1\le j\le k$,
\[
    a_k \ge \tfrac{1}{2}(H_k-H_j+1)\,a_j.
\]
\end{lemma}
\begin{proof}
Start with a $g$-expanded size-$k$ instance, and let $C$ denote its
optimal matching cost. Corollary~\ref{cor:geometric} gives
$\E[C]\le 2g\,a_k$. For the lower bound, retain the $j$ pairs with largest
multiplicities $G_i$, breaking ties by index. Let $h$ be the expected
average multiplicity of the retained pairs. Note that the retained
indices are independent of their locations, and hence the retained
instance is a size-$j$ instance with expected multiplicities $h$.
The locations that were not retained are independent of the retained locations and are drawn from $\mu$.
Applying Lemma~\ref{lem:weighted} with the retained
pairs as the original instance and the other pairs as the
appended pairs, and taking expectation over the retained locations,
we get 
\begin{equation}\label{eq:sandwich1}
    h\,a_j \le \E[C] \le 2g\,a_k,
\end{equation}
where the last inequality uses Corollary~\ref{cor:geometric}.

The comparison between $a_j$ and $a_k$ now depends on the ratio $h/g$.
The bounds hold for arbitrarily large mean multiplicities, and in this
limit we can compute the ratio using exponential random variables.
Take independent mean-one exponential variables $E_1,\ldots,E_k$
and set $G_i=\lceil tE_i\rceil$ for $t>0$. These are positive geometric
variables since $\Pr(G_i>b)=e^{-b/t}$ for every integer $b\ge 0$.
Rounding preserves the order of the values up to ties and changes each
value by less than one. Thus $g/t\to 1$ as $t\to\infty$, and $h/t$
converges to the expected average of the $j$ largest $E_i$.

To compute this average, view $E_1,\ldots,E_k$ as the lifetimes of
independent unit-rate clocks. The sum of the $j$ largest lifetimes can
be counted by charging each interval between successive expirations
once for each of the $j$ longest-lived clocks that is still active.
When $\ell$ clocks remain, $\min\{\ell,j\}$ of these clocks are active,
and the expected time to the next expiration is $1/\ell$ by
memorylessness. Summing over the stages gives
\[
    \sum_{\ell=1}^k\frac{\min\{\ell,j\}}{\ell}
    = (j-1)+\sum_{\ell=j}^k\frac{j}{\ell}
    = j(H_k-H_j+1)
\]
for the expected sum of the $j$ largest $E_i$. It follows that
$h/t\to H_k-H_j+1$. Dividing~\eqref{eq:sandwich1} by $t$ and taking
$t\to\infty$ proves the lemma.
\end{proof}

\subsection{Summing the online costs}\label{sec:sum}
\eat{
Choose $B$ to be the smallest integer with $H_B\ge4$. Then
$H_{B-1}<4$ and Proposition~\ref{prop:growth} gives $a_{Bj}\ge2a_j$.
For any $n\ge1$, let $q=\lfloor n/B\rfloor$. Monotonicity gives
$a_q\le a_n/2$, with the convention $a_0=0$. To bound the cost from indices
$q+1$ through $n$, group them into intervals
\[
    [r(q+1),(r+1)(q+1)-1],\qquad 1\le r\le B-1.
\]
These cover the range since $n<B(q+1)$. Each interval contributes at most
$1/r$ to the sum of reciprocals. Thus, with $T_0=0$,
\[
    T_n\le T_q+H_{B-1}a_n\le T_q+4a_n.
\]
Inducting on $n$ gives $T_n\le8a_n$, since
$8a_q+4a_n\le8a_n$. Lemma~\ref{lem:identity} gives the bound when the
servers are drawn independently from $\mu$, and Lemma~\ref{lem:fixed}
gives $1+2\cdot8=17$ for arbitrary $S$.
This proves Theorem~\ref{thm:main}.
}%end eat

Recall that by Lemma~\ref{lem:identity}, 
$T_n=\sum_{j=1}^n a_j/j$ is the expected cost of \SOAR when
the servers are also drawn independently from $\mu$.
We are left to prove $\sum_{j=1}^n a_j/j \le 5 a_n$.
The growth bound tells us how far back to go in this sum to find an
index $q$ with $a_q\le a_n/2$. Once we find such a $q$, induction can
pay for the first $q$ terms using half of our budget of $5a_n$. The
remaining task is to bound the terms after $q$ by the other half.
We bound this sum in the next proof.

\begin{lemma}
For every $n\ge 1$, $T_n\le 5a_n$.
\end{lemma}
\begin{proof}
We use strong induction on $n$. Fix $n$ and let $x_j=H_n-H_j$
for $1\le j\le n$. Combining Lemma~\ref{lem:growth} with
Corollary~\ref{cor:monotonicity} gives
\begin{equation}\label{eq:induct}
    a_j\le \phi(x_j)\cdot a_n,
    \text{ where }
    \phi(t):=\min\{1,2/(1+t)\}.
\end{equation}
Now, note that for $j<n$, the interval $[x_{j+1},x_j]$ has length $1/(j+1)$.
Since $\phi$ is non-increasing and at most
$1$, we get
\[
    \frac{\phi(x_j)}{j}
    \le \int_{x_{j+1}}^{x_j}\phi(t)\,dt
        +\frac1j-\frac1{j+1}.
\]
For any $1\le m\le n$, summing over $j=m, m+1,\ldots,n-1$ and adding the last term
$\phi(x_n)/n=1/n$ gives
\begin{equation}\label{eq:riemann1}
    \sum_{j=m}^n\frac{a_j}{j}
    \le  
    \left(\sum_{j=m}^{n-1} \frac{\phi(x_j)}{j} + \frac1n\right)\ a_n
    \le \left(\int_0^{x_m}\phi(t)\,dt+\frac1m\right)a_n,
\end{equation}
where the first inequality uses \eqref{eq:induct}.

\smallskip
\noindent\textbf{Case 1 ($H_n\le 8$).}
Taking $m=1$ in
\eqref{eq:riemann1} and using $x_1=H_n-1 \le 7$ gives
\[
    T_n
    \le \left(1+\int_0^7\phi(t)\,dt\right)a_n
    = (2+4\ln 2)a_n
    \le 5a_n.
\]

\smallskip
\noindent\textbf{Case 2 ($H_n>8$).}
We split the sum so that induction pays for its first part using
at most half of the budget. A harmonic gap of $3$ suffices, since
$\phi(3)=1/2$. Let $q$ be the largest index with $x_q\ge 3$.
Since $H_9\le 1+8/2=5$, we have $x_9>3$, and therefore, $9\le q<n$.
The inductive hypothesis gives
\[
    T_q\le 5a_q\le \frac52 a_n.
\]

By maximality of $q$, the remaining terms start at a gap
$x_{q+1}<3$. Applying \eqref{eq:riemann1} with $m=q+1$ gives
\[
    T_n-T_q
    \le \left(\int_0^3\phi(t)\,dt+\frac1{10}\right)a_n
    = \left(1+2\ln 2+\frac1{10}\right)a_n
    \le \frac52 a_n,
\]
where the last inequality uses $\ln 2<7/10$. Adding the two parts
completes the induction.
\end{proof}

Since $a_n$ is the expected optimal cost when the servers are also drawn
independently from $\mu$, the bound makes \SOAR $5$-competitive for
i.i.d.\ servers. Then, by Lemma~\ref{lem:fixed}, the competitive ratio 
for arbitrary server
locations $S$ is $2\cdot 5+1=11$, proving Theorem~\ref{thm:main}.

\section{Closing Remarks}\label{sec:closing}Now that there are several concurrent works obtaining constant-competitive algorithms for the stochastic online metric matching problem, it is natural to ask for the best achievable constant bound. Our primary focus in this paper was to present a short, intuitive proof of a constant competitive ratio, and not to present the best bound that AI models can produce. Experimenting with AI models, we found tighter constants but these involved substantially more complicated arguments, some of which we failed to understand completely. Going forward, we hope to encourage research directed at producing new and easy-to-understand ideas that lead to better bounds, or to obtain the optimal constant, even if it came at the expense of more complicated arguments.

\paragraph{AI disclosure.}

The arguments in this paper were developed with the help of Gemini~4 Carbon. Every proof was verified by the authors, who rewrote the manuscript by hand and take full responsibility for its content. The stronger bounds mentioned above were produced using a combination of models: GPT-6.2 Astra, Gemini~4 Carbon, and Claude Fable~5.2.

\bibliographystyle{alpha}
\bibliography{refs}

@article{BBGN,
  author  = {Bansal, N. and Buchbinder, N. and Gupta, A. and Naor, J.},
  title   = {A randomized {$O(\log^2 k)$}-competitive algorithm for metric bipartite matching},
  journal = {Algorithmica},
  volume  = {68},
  number  = {2},
  pages   = {390--403},
  year    = {2014}
}

@article{CKKZ,
  author  = {Chen, Y. and Kanoria, Y. and Kumar, A. and Zhang, W.},
  title   = {Feature-based dynamic matching},
  journal = {Operations Research},
  volume  = {74},
  number  = {2},
  pages   = {788--803},
  year    = {2026}
}

@misc{FMV,
  author       = {Fakcharoenphol, J. and Manurangsi, P. and Vajanopath, P.},
  title        = {{$O(1)$}-competitive stochastic online metric matching in general metrics},
  howpublished = {arXiv:2611.39159},
  year         = {2026}
}

@misc{FK,
  author       = {Fan, C. and Kang, M.},
  title        = {Constant competitive ratios for stochastic online metric matching},
  howpublished = {arXiv:2611.40856},
  year         = {2026}
}

@inproceedings{GGPW,
  author    = {Gupta, A. and Guruganesh, G. and Peng, B. and Wajc, D.},
  title     = {Stochastic online metric matching},
  booktitle = {ICALP},
  pages     = {67:1--67:14},
  year      = {2019}
}

@misc{Harada,
  author       = {Harada, T.},
  title        = {Online metric matching with unknown {i.i.d.}\ arrivals},
  howpublished = {arXiv:2611.04275},
  year         = {2026}
}

@article{KP,
  author  = {Kalyanasundaram, B. and Pruhs, K.},
  title   = {Online weighted matching},
  journal = {Journal of Algorithms},
  volume  = {14},
  number  = {3},
  pages   = {478--488},
  year    = {1993}
}

@article{Kanoria,
  author  = {Kanoria, Y.},
  title   = {Dynamic spatial matching},
  journal = {Annals of Applied Probability},
  volume  = {35},
  number  = {5},
  pages   = {3086--3118},
  year    = {2025}
}

@article{KMV,
  author  = {Khuller, S. and Mitchell, S. G. and Vazirani, V. V.},
  title   = {On-line algorithms for weighted bipartite matching and stable marriages},
  journal = {Theoretical Computer Science},
  volume  = {127},
  number  = {2},
  pages   = {255--267},
  year    = {1994}
}

@inproceedings{LVY,
  author    = {Li, Y. and Vitercik, E. and Yang, M.},
  title     = {Smoothed analysis of online metric matching with a single sample: Beyond metric distortion},
  booktitle = {ITCS},
  pages     = {94:1--94:23},
  year      = {2026}
}

@inproceedings{MNP,
  author    = {Meyerson, A. and Nanavati, A. and Poplawski, L.},
  title     = {Randomized online algorithms for minimum metric bipartite matching},
  booktitle = {SODA},
  pages     = {954--959},
  year      = {2006}
}

@inproceedings{Raghvendra,
  author    = {Raghvendra, S.},
  title     = {A robust and optimal online algorithm for minimum metric bipartite matching},
  booktitle = {APPROX/RANDOM},
  pages     = {18:1--18:16},
  year      = {2016}
}

@inproceedings{SYY,
  author    = {Saberi, A. and Yang, M. and Yu, S. H.},
  title     = {Stochastic online metric matching: Adversarial is no harder than stochastic},
  booktitle = {WINE},
  pages     = {102--118},
  year      = {2024}
}

@article{YY,
  author  = {Yang, M. and Yu, S. H.},
  title   = {Online metric matching: Beyond the worst case},
  journal = {Operations Research},
  volume  = {74},
  number  = {1},
  pages   = {130--140},
  year    = {2026}
}

@article{FHK,
  author       = {Bernhard Fuchs and
                  Winfried Hochst{\"{a}}ttler and
                  Walter Kern},
  title        = {Online matching on a line},
  journal      = {Theor. Comput. Sci.},
  volume       = {332},
  number       = {1-3},
  pages        = {251--264},
  year         = {2005},
  doi          = {10.1016/j.tcs.2004.10.028}
}

@inproceedings{GL,
  author       = {Anupam Gupta and
                  Kevin Lewi},
  title        = {The Online Metric Matching Problem for Doubling Metrics},
  booktitle    = {Automata, Languages, and Programming - 39th International Colloquium,
                  {ICALP}},
  pages        = {424--435},
  year         = {2012},
  doi          = {10.1007/978-3-642-31594-7_36}
}

@article{ABN,
  author       = {Antonios Antoniadis and
                  Neal Barcelo and
                  Michael Nugent and
                  Kirk Pruhs and
                  Michele Scquizzato},
  title        = {A $o(n)$-Competitive Deterministic Algorithm for Online Matching on
                  a Line},
  journal      = {Algorithmica},
  volume       = {81},
  number       = {7},
  pages        = {2917--2933},
  year         = {2019},
  doi          = {10.1007/s00453-019-00559-0}
}

@inproceedings{NR,
  author       = {Krati Nayyar and
                  Sharath Raghvendra},
  title        = {An Input Sensitive Online Algorithm for the Metric Bipartite Matching
                  Problem},
  booktitle    = {58th {IEEE} Annual Symposium on Foundations of Computer Science,
                  {FOCS}},
  pages        = {505--515},
  year         = {2017},
  doi          = {10.1109/FOCS.2017.53}
}

@inproceedings{Rag18,
  author       = {Sharath Raghvendra},
  title        = {Optimal Analysis of an Online Algorithm for the Bipartite Matching
                  Problem on a Line},
  booktitle    = {34th International Symposium on Computational Geometry, SoCG
                 },
  pages        = {67:1--67:14},
  year         = {2018},
  doi          = {10.4230/LIPIcs.SoCG.2018.67}
}

@article{PS,
  author       = {Enoch Peserico and
                  Michele Scquizzato},
  title        = {Matching on the Line Admits no $o(\sqrt{\log n})$-Competitive Algorithm},
  journal      = {{ACM} Trans. Algorithms},
  volume       = {19},
  number       = {3},
  pages        = {28:1--28:4},
  year         = {2023},
  doi          = {10.1145/3594873}
}

@article{KP00,
  author       = {Bala Kalyanasundaram and
                  Kirk Pruhs},
  title        = {The Online Transportation Problem},
  journal      = {{SIAM} J. Discrete Math.},
  volume       = {13},
  number       = {3},
  pages        = {370--383},
  year         = {2000},
  doi          = {10.1137/S0895480198342310}
}

@inproceedings{GKS,
  author       = {Varun Gupta and
                  Ravishankar Krishnaswamy and
                  Sai Sandeep},
  title        = {Permutation Strikes Back: The Power of Recourse in Online Metric Matching},
  booktitle    = {{APPROX/RANDOM} },
  pages        = {40:1--40:20},
  year         = {2020},
  doi          = {10.4230/LIPIcs.APPROX/RANDOM.2020.40}
}

@inproceedings{KVV,
  author       = {Richard M. Karp and
                  Umesh V. Vazirani and
                  Vijay V. Vazirani},
  title        = {An Optimal Algorithm for On-line Bipartite Matching},
  booktitle    = {Proceedings of the 22nd Annual {ACM} Symposium on Theory of Computing, {STOC}
                 },
  pages        = {352--358},
  year         = {1990},
  doi          = {10.1145/100216.100262}
}

@inproceedings{AGKM,
  author       = {Gagan Aggarwal and
                  Gagan Goel and
                  Chinmay Karande and
                  Aranyak Mehta},
  title        = {Online Vertex-Weighted Bipartite Matching and Single-bid Budgeted
                  Allocations},
  booktitle    = {Proceedings of the Twenty-Second Annual {ACM-SIAM} Symposium on Discrete
                  Algorithms, {SODA}},
  pages        = {1253--1264},
  publisher    = {{SIAM}},
  year         = {2011},
  doi          = {10.1137/1.9781611973082.95}
}

@article{MSVV,
  author       = {Aranyak Mehta and
                  Amin Saberi and
                  Umesh V. Vazirani and
                  Vijay V. Vazirani},
  title        = {{AdWords} and Generalized Online Matching},
  journal      = {J. {ACM}},
  volume       = {54},
  number       = {5},
  pages        = {22:1--22:19},
  year         = {2007},
  doi          = {10.1145/1284320.1284321}
}

@inproceedings{BJN,
  author       = {Niv Buchbinder and
                  Kamal Jain and
                  Joseph Naor},
  title        = {Online Primal-Dual Algorithms for Maximizing Ad-Auctions Revenue},
  booktitle    = {15th Annual European Symposium on Algorithms, {ESA}},
  pages        = {253--264},
  year         = {2007},
  doi          = {10.1007/978-3-540-75520-3_24}
}

@article{HTW,
  author       = {Zhiyi Huang and
                  Zhihao Gavin Tang and
                  David Wajc},
  title        = {Online Matching: {A} Brief Survey},
  journal      = {{ACM} SIGecom Exch.},
  volume       = {22},
  number       = {1},
  pages        = {135--158},
  year         = {2024},
  doi          = {10.1145/3699824.3699837}
}

@inproceedings{GM,
  author       = {Gagan Goel and
                  Aranyak Mehta},
  title        = {Online budgeted matching in random input models with applications
                  to Adwords},
  booktitle    = {Proceedings of the Nineteenth Annual {ACM-SIAM} Symposium on Discrete
                  Algorithms, {SODA}},
  pages        = {982--991},
  year         = {2008}
}

@inproceedings{KMT,
  author       = {Chinmay Karande and
                  Aranyak Mehta and
                  Pushkar Tripathi},
  title        = {Online bipartite matching with unknown distributions},
  booktitle    = {Proceedings of the 43rd {ACM} Symposium on Theory of Computing, {STOC}},
  pages        = {587--596},
  year         = {2011},
  doi          = {10.1145/1993636.1993715}
}

@inproceedings{MY,
  author       = {Mohammad Mahdian and
                  Qiqi Yan},
  title        = {Online bipartite matching with random arrivals: an approach based
                  on strongly factor-revealing {LPs}},
  booktitle    = {Proceedings of the 43rd {ACM} Symposium on Theory of Computing, {STOC}
               },
  pages        = {597--606},
  year         = {2011},
  doi          = {10.1145/1993636.1993716}
}

@inproceedings{KRTV,
  author       = {Thomas Kesselheim and
                  Klaus Radke and
                  Andreas T{\"{o}}nnis and
                  Berthold V{\"{o}}cking},
  title        = {An Optimal Online Algorithm for Weighted Bipartite Matching and Extensions
                  to Combinatorial Auctions},
  booktitle    = {European Symposium on Algorithms, {ESA}},
  pages        = {589--600},
  year         = {2013},
  doi          = {10.1007/978-3-642-40450-4_50}
}

@inproceedings{FMMM,
  author       = {Jon Feldman and
                  Aranyak Mehta and
                  Vahab S. Mirrokni and
                  S. Muthukrishnan},
  title        = {Online Stochastic Matching: Beating $1-1/e$},
  booktitle    = {50th Annual {IEEE} Symposium on Foundations of Computer Science,
                  {FOCS} },
  pages        = {117--126},
  year         = {2009},
  doi          = {10.1109/FOCS.2009.72}
}

\appendix
\section{Competitive Ratio of \FB and the Unknown i.i.d.\ Model}\label{sec:fairbias}

We now prove Lemma~\ref{lem:fb-vs-soar}, which states that for uniform 
requests over the server locations, the expected cost of \FB is at most that of \SOAR.

\subsection{Proof of Lemma~\ref{lem:fb-vs-soar}}

Recall that $S = (s_1,\ldots,s_n)$ denotes the server locations in the
metric space $(\mathcal X, d)$, and $\nu$ denotes the distribution of 
$s_I$ when $I$ is chosen uniformly at random from $[n] = \{1, 2, \ldots, n\}$. 
The \FB algorithm~\cite{GGPW} is the following: Suppose at a given step that 
$F \subseteq [n]$ is the set of unmatched server indices, with $|F| = j$. Before 
observing the arriving request, \FB fixes an optimal solution $\rho_F$ to the 
linear program
\begin{equation}\label{eq:fb-lp}
\begin{aligned}
\min_{\rho \ge 0} \quad & \sum_{r=1}^n \sum_{i \in F} \rho(r, i)\, d(s_r, s_i) \\
\text{s.t.} \quad & \sum_{i \in F} \rho(r, i) = \frac{1}{n} \qquad \text{for all } r \in [n], \\
& \sum_{r=1}^n \rho(r, i) = \frac{1}{j} \qquad \text{for all } i \in F.
\end{aligned}
\end{equation}
When the arriving request is realized as $s_I$ for a uniformly random index 
$I \in [n]$, \FB matches it to server $s_i$ ($i \in F$) with probability 
$n\,\rho_F(I, i)$ and removes $i$ from $F$. 

Conditioned on the current unmatched index set $F \subseteq [n]$ with $|F| = j$, 
the probability that \FB matches a given server $i \in F$ at this step is
\[
\sum_{r=1}^n \Pr(I = r) \cdot n\,\rho_F(r, i) 
= \sum_{r=1}^n \frac{1}{n} \cdot n\,\rho_F(r, i) 
= \frac{1}{j},
\]
and the conditional expected cost incurred by \FB at this step is
\[
\sum_{r=1}^n \frac{1}{n} \sum_{i \in F} n\,\rho_F(r, i)\, d(s_r, s_i) = W_F,
\]
where $W_F$ is the optimal objective value of~\eqref{eq:fb-lp}.
Since each available server in $F$ is removed with equal probability $1/j$, an 
induction on the step number shows that when $j$ servers remain, $F$ is a 
uniformly random $j$-subset of $[n]$. Therefore, $\E[\cost(\FB)] = \sum_{j=1}^n \E_F[W_F]$.

Now consider running a single step of \SOAR from the same unmatched index set 
$F$ ($|F| = j$) when the arriving request is $s_I$ ($I \in [n]$ uniform). \SOAR 
draws $j-1$ fake requests independently from $\nu$, randomly permutes the list 
of $j$ requests, computes a minimum-cost matching between these $j$ requests and 
$S_F := (s_i)_{i \in F}$, and matches $s_I$ to its partner $i^* \in F$. Define
\[
\tilde{\rho}_F(r, i) := \Pr(I = r \text{ and } i^* = i) 
\qquad \text{for } r \in [n],\; i \in F.
\]
Clearly $\tilde{\rho}_F(r, i) \ge 0$, and for every $r \in [n]$ we have 
$\sum_{i \in F} \tilde{\rho}_F(r, i) = \Pr(I = r) = 1/n$. Moreover, as shown in 
the proof of Lemma~\ref{lem:identity}, because $s_I$ and the $j-1$ fake requests 
are $j$ independent draws from $\nu$, the matched server index $i^*$ is 
uniformly distributed over $F$, which gives
\[
\sum_{r=1}^n \tilde{\rho}_F(r, i) = \Pr(i^* = i) = \frac{1}{j} 
\qquad \text{for all } i \in F.
\]
Thus $\tilde{\rho}_F$ is a feasible solution to~\eqref{eq:fb-lp}, whose 
objective value equals the conditional expected step cost of \SOAR on $S_F$, 
namely
\[
W_F \le \sum_{r=1}^n \sum_{i \in F} \tilde{\rho}_F(r, i)\, d(s_r, s_i) 
= \E[d(s_I, s_{i^*})] 
= \frac{1}{j}\,\E_{R_j \sim \nu^j}[M(S_F, R_j)].
\]
Taking expectation over a uniformly random $j$-subset $F \subseteq [n]$ gives 
$\E_F[W_F] \le b_j(S)/j$, where $b_j(S)$ is defined with respect to $\nu$. 
Summing over $j = 1,\ldots,n$ and applying Lemma~\ref{lem:identity} and 
Theorem~\ref{thm:main} yields
\[
\E[\cost(\FB)] = \sum_{j=1}^n \E_F[W_F] 
\le \sum_{j=1}^n \frac{b_j(S)}{j} 
= \E[\cost(\SOAR)] 
\le 11\,\OPT_\nu(S). \qedhere
\]

\subsection{Competitive Ratio of \FB for general request distributions (Proof of Theorem~\ref{thm:fb})}

Lemma 2.1 in \cite{GGPW} gives the following reduction from the general 
online stochastic metric matching problem to the special case above, i.e.,
where the requests are drawn uniformly from the server locations.

\begin{lemma}[Lemma 2.1 in \cite{GGPW}]\label{lem:unitogen}
    Given an $\alpha$-competitive algorithm for the uniform 
    distribution over server locations $\nu$, there is a 
    $(2\alpha +1)$-competitive algorithm for any distribution $\mu$.
\end{lemma}

Combining with Lemma~\ref{lem:fb-vs-soar} and using \FB to denote the 
extension to a general request distribution $\mu$ as given in 
Lemma~\ref{lem:unitogen}, we obtain Theorem~\ref{thm:fb}.

\subsection{Unknown i.i.d.\ arrivals (Proof of Theorem~\ref{thm:unknown})}

We now invoke the reductions of~\cite{FMV} and~\cite{Harada}
to extend Lemma~\ref{lem:fb-vs-soar} to the {\em unknown} i.i.d.\ model. 
Specifically, we use the following reduction due to \cite{FMV}.
(A similar reduction with a slightly weaker bound is given in 
Theorem~6.2 of \cite{Harada}.)

\begin{lemma}[Theorem 1.2 in \cite{FMV}]\label{lem:knowntounknown}
If \FB is $\rho$-competitive
under i.i.d.\ arrivals from the uniform distribution over server 
locations, then there is an algorithm (called {\sc Empirical-Fair-Bias})
that is $(4\rho + 1)$-competitive for every 
unknown request distribution $\mu$ on $(\mathcal X, d)$. 
\end{lemma}

Combining Lemma~\ref{lem:knowntounknown} with Lemma~\ref{lem:fb-vs-soar} 
($\rho = 11$) completes the proof of Theorem~\ref{thm:unknown}.

\section{A Simple Lower Bound for Known Distributions (Proof of Theorem~\ref{thm:lb})}\label{app:lb}

We now prove Theorem~\ref{thm:lb}, i.e., that even on a uniform metric with a known arrival distribution, no online algorithm can achieve a competitive ratio better than $e/2 - o(1) \approx 1.36$.

Let $\mathcal{X}$ consist of $n$ points at pairwise distance~$1$. Place one server at each point of $\mathcal{X}$, and let $\mu$ be the uniform distribution over $\mathcal{X}$. At each point that receives a request, an optimal offline matching pairs one request with the server there at cost~$0$ and matches all remaining requests at cost~$1$. The offline cost is therefore the number of points receiving no request. Each point is missed with probability $(1 - 1/n)^n$, giving $\OPT_\mu(S) = n(1 - 1/n)^n < n/e$.

For any online algorithm, when $j$ free servers remain they occupy $j$ distinct points regardless of past choices. Since the next request is uniform and independent of the history, with probability $1 - j/n$ its location has no free server and the algorithm pays~$1$. Summing over $j = 1,\dots,n$ gives expected cost at least $\sum_{j=1}^n (1 - j/n) = (n-1)/2$, and dividing by $\OPT_\mu(S) < n/e$ gives $e/2 - O(1/n)$.

\end{document}